\pdfoutput=1
\documentclass[aps,prl,reprint,superscriptaddress,amsmath,amssymb]{revtex4-2}
\usepackage{graphicx,bm,xcolor,braket,times}
\usepackage[colorlinks=true,allcolors=blue]{hyperref}

\begin{document}

\title{Fractional-power magnon damping in altermagnetic Fermi liquids}

\author{Kosuke Nogaki}
\email[]{kosuke.nogaki.scphys@niigata-u.ac.jp}
\affiliation{Department of Physics, Niigata University, Niigata 950-2181, Japan}
\affiliation{Institute for Research Administration, Niigata University, Niigata 950-2181, Japan}
\affiliation{RIKEN Center for Emergent Matter Science (CEMS), Wako 351-0198, Japan}

\begin{abstract}
On the Fermi surface of an altermagnetic Fermi liquid, the spin splitting vanishes at the intersections with nodal surfaces, near which the Nambu--Goldstone magnon decays into spin-flip particle-hole pairs.
We show that the magnon linewidth at wave number $q$ scales as a fractional power $q^{1+2/\ell}$ when the Fermi surface has an $\ell$-fold point node with $\ell>2$.
We formulate the conditions for observing the fractional power law, and a first-principles evaluation for CrSb identifies a larger Fermi pocket hosting the point node and fewer off-axis nodal-plane crossings as routes to experimental observation.
\end{abstract}

\maketitle

\textit{Introduction.}---The low-energy excitations of a quantum many-body system are determined by the ground state and govern the low-temperature thermodynamic, transport, and spectroscopic properties, which therefore provide information on the nature of the ground state~\cite{AGD,NozieresBook,PinesNozieres,AndersonBasic,YamadaBook}.
In unconventional superconductors, for example, the quasiparticle density of states near the gap nodes leads to power-law temperature dependences of the specific heat, thermal conductivity, and nuclear spin-lattice relaxation rate, which have been used to determine the gap structure~\cite{SigristUeda,YanaseReview,MatsudaReview}.
In a Fermi liquid with a spontaneously broken continuous symmetry~\cite{AbrikosovDzyaloshinskii,DzyaloshinskiiKondratenko,WuSpinPomeranchuk,Gunnink,Rostami}, the low-energy excitations are quasiparticles near the Fermi surface and Nambu--Goldstone modes~\cite{Nambu1960,NambuJonaLasinio,Goldstone1961,GoldstoneSalamWeinberg,Hidaka,WatanabeMurayama}.
When spin-rotation symmetry is broken, the Nambu--Goldstone magnon and the quasiparticles decouple in the low-energy limit because the electron-magnon coupling vanishes~\cite{WatanabeVishwanath}.
At finite energy, the magnon decays into particle-hole pairs, so that the magnon linewidth $\Gamma$ provides information on the electronic structure near the Fermi surface.

Altermagnets are collinear magnets whose opposite-spin sublattices are connected by a crystal rotation but not by a translation or an inversion~\cite{Smejkal,SmejkalLandscape}.
The rotation enforces zero net magnetization and reverses the sign of the nonrelativistic spin splitting, which is proportional to a form factor $\phi_{\bm{k}}$ and therefore vanishes on nodal surfaces $\phi_{\bm{k}}=0$ fixed by crystal symmetry~\cite{Smejkal,Roig}.
The even-parity splitting is classified into $d$, $g$, and $i$ waves~\cite{Smejkal,SmejkalLandscape} within the spin-group formalism~\cite{BrinkmanElliott,LitvinOpechowski,Litvin1977,LiuSpinGroup,WatanabeSpinGroup,XiaoSSG,ChenSSG,JiangSSG,NomotoSSG}.
Earlier, the splitting had been obtained from spin-channel Pomeranchuk instabilities~\cite{WuZhang,WuSpinPomeranchuk,Ahn2019}, identified in collinear antiferromagnets~\cite{Naka2019,Yuan2020} together with the anomalous Hall effect~\cite{Smejkal2020,Naka2020}, and related to the ordering pattern~\cite{Hayami2019,Hayami2020} within the multipole description of magnetic order~\cite{Suzuki2017,Hayami2018,WatanabeYanase2018,Suzuki2019}.

Magnons in altermagnets were predicted to split into branches of opposite chirality~\cite{SmejkalChiral}, and the split branches were observed by inelastic neutron scattering in semiconducting MnTe~\cite{LiuMnTe} and metallic CrSb~\cite{SinghCrSb}.
For metals, previous calculations reported a strongly direction-dependent Landau damping~\cite{Costa,Beida} and linewidths fitted by $q^2$ at finite wave number $q$~\cite{Hannappel,Beida}, whereas magnons in insulating altermagnets decay through magnon-magnon interactions~\cite{Eto}.

A magnon in a metallic magnet can decay into spin-flip particle-hole excitations where the magnon dispersion overlaps the spin-flip continuum.
In an altermagnetic Fermi liquid, spin-flip excitations extend down to zero energy where the nodal surfaces intersect the Fermi surface, whereas in a ferromagnetic metal the uniform exchange splitting opens a spin-flip gap.
At small $q$, energy conservation restricts magnon decay to Fermi-surface states with small spin splitting, so that the asymptotic form of the linewidth as $q\to0$ is determined by the phase space near the zeros of the spin splitting on the Fermi surface.

In this Letter, we show that the linewidth of the Nambu--Goldstone magnon in an altermagnetic Fermi liquid is governed by the distribution of the spin splitting over the Fermi surface.
The linewidth scales as $q^2$ for nodal lines and as a fractional power $q^{1+2/\ell}$ for an $\ell$-fold point node, which forms where the Fermi surface crosses the axis on which $\ell>2$ nodal planes meet.
We further identify the conditions for observing the fractional power law and evaluate them for CrSb from first principles.

\textit{Model.}---We consider a single-band altermagnetic Fermi liquid without spin-orbit coupling, described by the mean-field Hamiltonian
\begin{equation}
 \mathcal H(\bm k)=\xi_{\bm k}-\Delta\phi_{\bm k}\sigma_z,
 \label{eq:hmf}
\end{equation}
where $\xi_{\bm k}$ is the band dispersion measured from the chemical potential, $\Delta$ is the order-parameter amplitude, and $\sigma_z$ is the $z$ component of the Pauli matrices $\bm\sigma$.
The even-parity form factor $\phi_{\bm k}$ is odd under a crystal symmetry preserving $\xi_{\bm k}$, giving zero net magnetization and a spin splitting $2\Delta|\phi_{\bm k}|$ that vanishes on the nodal surfaces $\phi_{\bm k}=0$.

Equation~\eqref{eq:hmf} is obtained in the Hartree approximation from the minimal separable spin-triplet interaction
\begin{equation}
 H_{\mathrm{int}}=-\frac{V}{2}\int\frac{d^3q}{(2\pi)^3}\,g(\bm q)\,
 \bm O_\phi(\bm q)\cdot\bm O_\phi(-\bm q),
 \label{eq:Hint}
\end{equation}
where $V$ is the unit-cell volume, momentum integrals run over the Brillouin zone, and $\bm O_\phi(\bm q)=\int[d^3k/(2\pi)^3]\allowbreak\,\phi_{\bm k}c^\dagger_{\bm k-\bm q/2}\bm\sigma c_{\bm k+\bm q/2}$ with two-component electron operators normalized as $\{c_{\bm k s},c^\dagger_{\bm k' s'}\}=(2\pi)^3\delta(\bm k-\bm k')\delta_{ss'}$.
The order-parameter amplitude obeys $\Delta=g(\bm 0)\,V\sum_{s=\pm1}\int[d^3k/(2\pi)^3]\allowbreak\,s\phi_{\bm k}\,n_{\mathrm{F}}(\xi_{\bm k}-s\Delta\phi_{\bm k})$, with the Fermi distribution function $n_{\mathrm{F}}$.
In the conserving random-phase approximation~\cite{LuttingerWard,Luttinger1960,BaymKadanoff,Baym1962}, the transverse exchange-field propagator is $D(\bm q,\omega)=[g(\bm q)^{-1}-\Pi_{\phi\phi}(\bm q,\omega)]^{-1}$, where $\Pi_{\phi\phi}$ is the $2\times2$ spin bubble of Eq.~\eqref{eq:hmf} with vertices $\phi_{\bm k}$.
A long-wavelength expansion gives $(D^{-1})_{xx}\simeq\rho q^2-\kappa\omega^2-\mathrm{i}\,\mathrm{Im}\,\Pi_{\phi\phi}^{xx}$ with stiffness $\rho$ and $\kappa=\Pi_{00}^{xx}(\bm 0,0)/(4\Delta^2)$, where the subscript $0$ denotes the vertex $1$~\cite{NoteStiffness}.
For $\rho>0$, $D$ has a Nambu--Goldstone magnon pole at $\omega=cq-\mathrm{i}\Gamma$ with speed $c=\sqrt{\rho/\kappa}$ and linewidth
\begin{equation}
 \Gamma(\bm q)=\frac{\mathrm{Im}\,\Pi_{\phi\phi}^{xx}(\bm q,cq)}{2\kappa cq}.
 \label{eq:Gamma}
\end{equation}
In the same approximation, the transverse spin susceptibility is $\chi_{00}=\Pi_{00}+\Pi_{0\phi}D\Pi_{\phi0}$, where the mixed bubble $\Pi_{0\phi}$ is nonzero at finite $\omega$ and couples the uniform transverse spin to $D$.
Hence $\chi_{00}$ shares the pole at $\omega=cq-\mathrm{i}\Gamma$.
For $\Gamma\ll cq$, the inelastic neutron scattering intensity, which is proportional to $\mathrm{Im}\,\chi_{00}^{xx}(\bm q,\omega)$, therefore exhibits a Lorentzian magnon peak of half width at half maximum $\Gamma$.

\textit{Splitting density of states and magnon damping.}---With $E_{\bm k s}=\xi_{\bm k}-sd_{\bm k}$ and $d_{\bm k}=\Delta\phi_{\bm k}$ for spin $s=\pm1$, the imaginary part of the transverse bubble reads
\begin{align}
 \mathrm{Im}\,\Pi_{\phi\phi}^{xx}(\bm q,\omega)={}&\pi V\sum_s\int\frac{d^3k}{(2\pi)^3}\,\phi_{\bm k}^2\,\delta(E_f-E_i-\omega)\nonumber\\
 &\times\bigl[n_{\mathrm{F}}(E_i)-n_{\mathrm{F}}(E_f)\bigr],
 \label{eq:ImPiExact}
\end{align}
where $E_i=E_{\bm k-\bm q/2,s}$ and $E_f=E_{\bm k+\bm q/2,-s}$ are the initial and final energies.
To linear order in $q$, the transition energy is $E_f-E_i=2sd_{\bm k}+\bm v_{\bm k}\cdot\bm q$ with $\bm v_{\bm k}=\nabla_{\bm k}\xi_{\bm k}$, because the gradient of $d_{\bm k}$ shifts $E_i$ and $E_f$ equally.
We write $d^3k=d\xi\,dS_\xi/|\bm v_{\bm k}|$, where $dS_\xi$ is the area element of the constant-energy surface $\xi_{\bm k}=\xi$.
At low temperatures and small $\omega=cq$, we evaluate $dS_\xi$, $d_{\bm k}$, and $\bm v_{\bm k}$ on the surface $\xi_{\bm k}=0$ and denote them by $dS$, $d_{\mathrm{F}}=d_{\bm k}|_{\xi_{\bm k}=0}$, and $\bm v_{\mathrm{F}}=\bm v_{\bm k}|_{\xi_{\bm k}=0}$.
The surface $\xi_{\bm k}=0$ coincides with the spin-split Fermi surfaces $E_{\bm ks}=0$ on the nodal surfaces and is referred to below as the Fermi surface.
Using $\int d\xi\,[n_{\mathrm{F}}(E_i)-n_{\mathrm{F}}(E_i+\omega)]=\omega$ and $\sum_s\delta(2sd_{\mathrm{F}}+\bm v_{\mathrm{F}}\cdot\bm q-\omega)=\frac12\delta\bigl(|d_{\mathrm{F}}|-|\omega-\bm v_{\mathrm{F}}\cdot\bm q|/2\bigr)$, we reduce Eq.~\eqref{eq:Gamma} to
\begin{equation}
 \Gamma(\bm q)\simeq\frac{V}{32\pi^2\kappa\Delta^2}\!\int_{\xi_{\bm k}=0}\!\frac{dS}{v_{\mathrm{F}}}\,d_{\mathrm{F}}^2\,\delta\bigl(|d_{\mathrm{F}}|-\tfrac12|c-\bm v_{\mathrm{F}}\cdot\hat{\bm q}|q\bigr),
 \label{eq:GammaSurface}
\end{equation}
with $v_{\mathrm{F}}=|\bm v_{\mathrm{F}}|$ and $\hat{\bm q}=\bm q/q$.

In Eq.~\eqref{eq:GammaSurface}, the delta function selects states with $|d_{\mathrm{F}}|=|c-\bm v_{\mathrm{F}}\cdot\hat{\bm q}|\,q/2$, which at small $q$ lie only near the nodal surfaces $\phi_{\bm k}=0$.
We characterize the distribution of $|d_{\mathrm{F}}|$ on the Fermi surface by the splitting density of states
\begin{equation}
 \mathcal D(E)=V\int_{\xi_{\bm k}=0}\frac{dS}{(2\pi)^3v_{\mathrm{F}}}\,\delta\bigl(E-|d_{\mathrm{F}}|\bigr)
 \label{eq:splittingDOS}
\end{equation}
for $E>0$.
We partition the small-splitting region on the Fermi surface into patches $n$ small enough that $\bm v_{\mathrm{F}}$ can be approximated by a constant $\bm v_n$ in each patch.
In patch $n$, with the Doppler-shifted speed $\tilde c_n(\hat{\bm q})=|c-\bm v_n\cdot\hat{\bm q}|$, the delta function in Eq.~\eqref{eq:GammaSurface} selects states with the resonant spin splitting $2|d_{\mathrm{F}}|=\tilde c_n q$, and Eq.~\eqref{eq:splittingDOS} gives
\begin{equation}
 \Gamma(\bm q)\simeq\sum_n\frac{\pi q^2}{16\kappa\Delta^2}\,
 \tilde c_n^2\,\mathcal D_n(\tilde c_n q/2),
 \label{eq:GammaDOS}
\end{equation}
where $\mathcal D_n(E)$ is the contribution of patch $n$ to $\mathcal D(E)$.

Integrating Eq.~\eqref{eq:splittingDOS} over $E>0$ yields the finite single-spin density of states at the Fermi level.
Because $\mathcal D(E)\ge0$, a power law $\mathcal D(E)\propto E^{-\alpha}$ as $E\to0$ requires $\alpha<1$.
When a patch with $\tilde c_n>0$ carries the leading $E^{-\alpha}$ behavior, Eq.~\eqref{eq:GammaDOS} gives
\begin{equation}
 \Gamma(\bm q)\sim q^{2-\alpha}.
 \label{eq:GammaScaling}
\end{equation}
Equation~\eqref{eq:GammaScaling} yields $\Gamma(\bm q)\sim q^2$ for $\alpha=0$ and a fractional exponent $1<2-\alpha<2$ for $0<\alpha<1$.
A logarithmic divergence $\mathcal D(E)\propto\log(\Delta/E)$ similarly gives $\Gamma(\bm q)\sim q^2\log[\Delta/(cq)]$.
In all cases, the ratio $\Gamma(\bm q)/(cq)$ vanishes as $q\to0$, so that the magnon in the altermagnetic Fermi liquid is underdamped.

\textit{Classification of Fermi-surface zeros.}---Away from intersections of nodal surfaces, $\nabla_{\bm k}\phi_{\bm k}$ is nonzero on each nodal surface.
When the Fermi surface crosses a nodal surface transversally along a line $L$, the splitting expands as $d_{\mathrm{F}}\simeq(\partial_u d_{\mathrm{F}})u$ in the coordinate $u$ along the Fermi surface perpendicular to $L$, with $\partial_u d_{\mathrm{F}}\neq0$ on $L$.
Integrating $\delta(E-|d_{\mathrm{F}}|)$ over $u$ in Eq.~\eqref{eq:splittingDOS} yields the $E$-independent factor $2/|\partial_u d_{\mathrm{F}}|$, so that the contribution of $L$ to $\mathcal D(E)$ approaches a constant as $E\to0$ [Table~\ref{tab:classification}].
If the Fermi surface is accidentally tangent to a nodal surface along a line, $d_{\mathrm{F}}\propto u^2$ gives $\mathcal D(E)\propto E^{-1/2}$.

\begin{table}[tb]
 \caption{Classification of zeros of $d_{\mathrm{F}}$ on the Fermi surface: local splitting pattern (orange for $d_{\mathrm{F}}>0$, blue for $d_{\mathrm{F}}<0$, and dark for $|d_{\mathrm{F}}|<E$ at a common small $E$), local form of $d_{\mathrm{F}}$, splitting density of states $\mathcal D(E)$ as $E\to0$, and magnon linewidth $\Gamma(\bm q)$ away from $\tilde c_n=0$.
 The $\ell$-fold point nodes with $\ell>2$ occur for the bulk $g$ ($\ell=3$), planar $g$ ($\ell=4$, pattern shown), and planar $i$ ($\ell=6$) waves.}
 \label{tab:classification}
 \begin{ruledtabular}
  \begin{tabular}{@{\extracolsep{\fill}}l@{\hspace{4pt}}c@{\hspace{4pt}}c@{\hspace{4pt}}c@{\hspace{4pt}}c@{}}
   Zero & Pattern & Local $d_{\mathrm{F}}$ & $\mathcal D(E)$ & $\Gamma(\bm q)$ \\
   \hline
   Nodal line & \rule{0pt}{13pt}$\vcenter{\hbox{\includegraphics[width=0.28in]{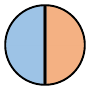}}}$ & $u$ & $\mathrm{const.}$ & $q^2$ \\[2pt]
   Tangent & $\vcenter{\hbox{\includegraphics[width=0.28in]{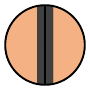}}}$ & $u^2$ & $E^{-1/2}$ & $q^{3/2}$ \\[2pt]
   $\vcenter{\hbox{\shortstack[l]{$2$-fold point\\node, saddle}}}$ & $\vcenter{\hbox{\includegraphics[width=0.28in]{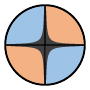}}}$ & $\vcenter{\hbox{\shortstack{$\varrho^2\sin2\theta$,\\$u_1u_2$}}}$ & $\log(\Delta/E)$ & $q^2\log[\Delta/(cq)]$ \\[11pt]
   $\vcenter{\hbox{\shortstack[l]{$\ell$-fold point\\node ($\ell>2$)}}}$ & $\vcenter{\hbox{\includegraphics[width=0.28in]{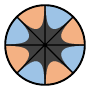}}}$ & $\varrho^\ell\sin(\ell\theta)$ & $E^{2/\ell-1}$ & $q^{1+2/\ell}$ \\[1pt]
  \end{tabular}
 \end{ruledtabular}
\end{table}

Higher-order zeros protected by crystal symmetry arise where several nodal planes meet, because $\nabla_{\bm k}\phi_{\bm k}$ vanishes on the intersection line.
The planar $d$, $g$, and $i$ waves, $\phi_{\bm k}\propto\mathrm{Im}[(k_x+\mathrm{i}k_y)^\ell]$ ($\ell=2,4,6$), have $\ell$ vertical nodal planes meeting on the $k_z$ axis, and the CrSb-type bulk $g$ wave, $\phi_{\bm k}\propto k_zk_x(k_x^2-3k_y^2)$, has three vertical nodal planes ($\ell=3$) and the horizontal nodal plane $k_z=0$~\cite{Smejkal,Roig}.
In a patch $p$ crossing the $k_z$ axis, rotation symmetry makes $\bm v_p$ parallel to the axis.
In polar coordinates $(\varrho,\theta)$ on the Fermi surface with $\theta$ measured from a vertical nodal plane, $d_{\mathrm{F}}$ has an $\ell$-fold point node,
\begin{equation}
 d_{\mathrm{F}}\simeq A_\ell\varrho^\ell\sin(\ell\theta),\qquad dS\simeq\varrho\,d\varrho\,d\theta,
 \label{eq:polarNode}
\end{equation}
with $A_\ell\neq0$ (away from $k_z=0$ for the bulk $g$ wave).
Integrating Eq.~\eqref{eq:splittingDOS} over $\varrho<\Lambda$ gives
\begin{subequations}
 \label{eq:polarDOS}
 \begin{align}
 \mathcal D_{p,\ell=2}(E)&\simeq\frac{V}{4\pi^3|\bm v_p|\,|A_2|}\log\frac{2|A_2|\Lambda^2}{E},
 \label{eq:polarDOSD}\\
 \mathcal D_{p,\ell>2}(E)&\simeq\frac{VC_\ell}{4\pi^3\ell|\bm v_p|\,|A_\ell|^{2/\ell}}\,E^{2/\ell-1},
 \label{eq:polarDOSL}
 \end{align}
\end{subequations}
where $\Lambda$ is the cutoff radius within which Eq.~\eqref{eq:polarNode} holds and $C_\ell=\frac12\int_0^{2\pi}d\theta\,|\sin\ell\theta|^{-2/\ell}$ for $\ell>2$.
Where the Fermi surface crosses the intersection line of two nodal planes away from the axis, $d_{\mathrm{F}}$ takes the saddle form $d_{\mathrm{F}}\propto u_1u_2$ in local Fermi-surface coordinates $(u_1,u_2)$, and Eq.~\eqref{eq:splittingDOS} gives the same logarithmic divergence $\mathcal D_n(E)\propto\log(\Delta/E)$ as for the $2$-fold point node [Eq.~\eqref{eq:polarDOSD}].

\textit{Fractional-power linewidth and anisotropy.}---Substituting Eq.~\eqref{eq:polarDOS} into Eq.~\eqref{eq:GammaDOS} gives the contribution of an axis-crossing patch $p$ to $\Gamma(\bm q)$,
\begin{subequations}
 \label{eq:polarWidths}
 \begin{align}
 \Gamma_{p,\ell=2}(\bm q)&\simeq\frac{V\tilde c_p^2}{64\pi^2\kappa\Delta^2|\bm v_p|\,|A_2|}\,q^2\log\frac{4|A_2|\Lambda^2}{\tilde c_p q},
 \label{eq:widthD}\\
 \Gamma_{p,\ell>2}(\bm q)&\simeq\frac{2^{1-2/\ell}VC_\ell\tilde c_p^{1+2/\ell}}{64\pi^2\ell\kappa\Delta^2|\bm v_p|\,|A_\ell|^{2/\ell}}\,q^{1+2/\ell}.
 \label{eq:widthL}
 \end{align}
\end{subequations}
Summing Eq.~\eqref{eq:polarWidths} over axis-crossing patches gives the axis term $\Gamma_{\mathrm{axis}}(\bm q)$, which scales as $q^{3/2}$, $q^{4/3}$, and $q^{5/3}$ for the planar $g$, planar $i$, and bulk $g$ waves, respectively [Table~\ref{tab:classification}].
The off-axis terms in Eq.~\eqref{eq:GammaDOS} are of order $q^2$ from nodal lines~\cite{WuSpinPomeranchuk} and $q^2\log[\Delta/(cq)]$ from saddle points, so that $\Gamma_{\mathrm{axis}}$ dominates as $q\to0$ for $\ell>2$.
If the Fermi surface crosses the nodal planes only transversally along nodal lines, the $d$, $g$, and $i$ waves all yield $\Gamma(\bm q)\sim q^2$, so that the exponent is set by the order of the zero on the Fermi surface rather than by the symmetry of $\phi_{\bm k}$ alone.

At finite $q$, the competition between the axis and off-axis terms depends on $\hat{\bm q}$ through $\tilde c_p(\hat{\bm q})=|c-\bm v_p\cdot\hat{\bm q}|$, which sets both the factor $\tilde c_p^{1+2/\ell}$ in Eq.~\eqref{eq:widthL} and the resonant splitting $2|d_{\mathrm{F}}|=\tilde c_p q=(\tilde c_p/c)\omega$.
Since $\bm v_p$ is parallel to $\hat{\bm z}$ on the axis, $\tilde c_p$ depends only on $\hat{\bm z}\cdot\hat{\bm q}$.
In typical metals with $c\ll|\bm v_p|$, $\tilde c_p$ equals $c$ for $\bm q\perp\hat{\bm z}$ and reaches $|\bm v_p|\pm c\simeq|\bm v_p|$ for $\bm q\parallel\hat{\bm z}$.
For $\bm q\perp\hat{\bm z}$, the small $\tilde c_p$ suppresses $\Gamma_{\mathrm{axis}}$ relative to the contributions of off-axis zeros whose Fermi velocities have in-plane components, whereas for $\bm q\parallel\hat{\bm z}$, the larger $\tilde c_p$ enhances $\Gamma_{p,\ell>2}(\bm q)$ at a given $q$ by a factor of $(|\bm v_p|/c)^{1+2/\ell}$ relative to $\bm q\perp\hat{\bm z}$.
However, because the resonant splitting $2|d_{\mathrm{F}}|=(\tilde c_p/c)\omega$ must stay below $2|A_\ell|\Lambda^\ell$ for Eq.~\eqref{eq:polarNode} to apply, Eq.~\eqref{eq:widthL} holds only for $\omega\lesssim E_{\mathrm{asym}}=(c/\tilde c_p)\,2|A_\ell|\Lambda^\ell$.
The upper bound $E_{\mathrm{asym}}$ shrinks to $(c/|\bm v_p|)\,2|A_\ell|\Lambda^\ell$ for $\bm q\parallel\hat{\bm z}$.

\textit{Material conditions.}---In a real material, the fractional-power linewidth of Eq.~\eqref{eq:widthL} requires two electronic-structure conditions:
(i)~the Fermi surface crosses the rotation axis where the vertical nodal planes meet (the $k_z$ axis), and
(ii)~the crossing band is an orbital singlet on the axis, so that $d_{\mathrm{F}}$ is analytic in $(k_x,k_y)$ and Eq.~\eqref{eq:polarNode} holds~\cite{NoteDoublet}.
A third condition bounds the magnon energy $\omega=cq$ from above:
(iii)~$\omega$ lies below both $E_{\mathrm{asym}}$ and the crossover scale $E_*$, below which $\Gamma_{\mathrm{axis}}$ exceeds the off-axis terms.

\begin{figure*}[tb]
 \centering
 \includegraphics[width=\textwidth]{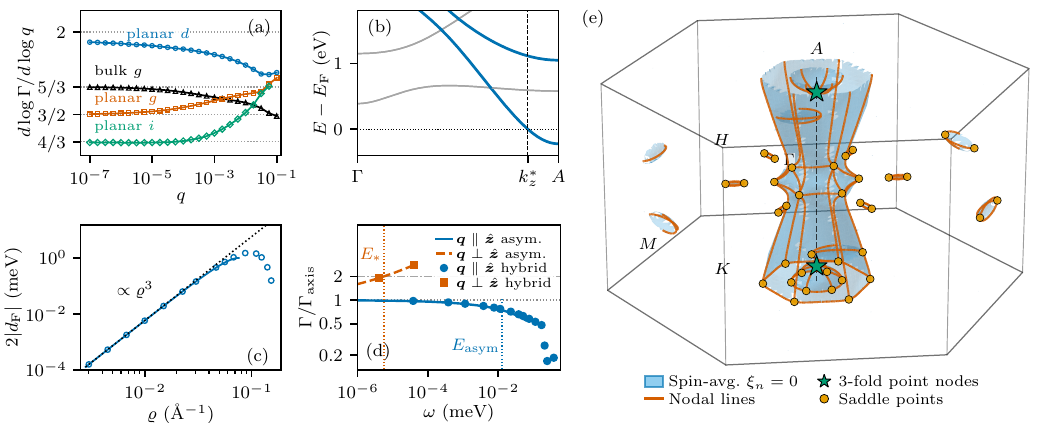}
 \caption{Full-band verification in three-dimensional single-band lattice models [(a)] and electronic structure, spin splitting, magnon-damping scales, and nodal geometry of CrSb without spin-orbit coupling [(b)--(e)].
 (a)~Local linewidth exponent $d\log\Gamma/d\log q$ for $\bm q=q\hat{\bm x}$ compared with the predicted values (dotted lines).
 (b)~Bands of CrSb from the first-principles calculation for one spin along the $\Gamma$--$A$ line, with orbital singlets (blue) and doublets (gray). The spin-up and spin-down energies agree within $0.030$~meV over the sampled path, and the dashed line marks the Fermi-level crossing at $k_z^*\simeq0.85\pi/c_{\mathrm{lat}}$.
 (c)~Fermi-surface splitting $2|d_{\mathrm{F}}|$ along $|\sin3\theta|=1$ on the $A$-point pocket versus distance $\varrho$ along the Fermi surface from the axis crossing (circles), with $2|A_3|\varrho^3+b_5\varrho^5$ for $|A_3|=2.87$~eV\,\AA$^3$ and $b_5=-600$~eV\,\AA$^5$ (solid line) and $2|A_3|\varrho^3$ (dotted line).
 (d)~Ratio $\Gamma/\Gamma_{\mathrm{axis}}$ in the symmetrized Wannier model from the asymptotic expansion (curves) and from the hybrid response (symbols), which combines asymptotics with local direct integration around axis crossings and leading saddle points. Vertical dotted lines mark $E_*$ ($\bm q\perp\hat{\bm z}$) and $E_{\mathrm{asym}}$ ($\bm q\parallel\hat{\bm z}$). For $\bm q\parallel\hat{\bm z}$, the drop at $0.18$--$0.25$~meV is attributed to the end of the spin-flip resonance on the $A$-point pocket.
 (e)~Spin-averaged surfaces $\xi_n(\bm k)=(E_{\uparrow n}+E_{\downarrow n})/2-E_{\mathrm{F}}=0$ (shaded) in the first Brillouin zone of the symmetrized Wannier model. These surfaces coincide with the spin-split Fermi surfaces along the nodal lines on the five nodal planes (curves), at the two $3$-fold point nodes on the $\Gamma$--$A$ line (stars), and at the $36$ off-axis saddle points (circles).}
 \label{fig:crsb}
\end{figure*}

\textit{Full-band calculations.}---We test Eq.~\eqref{eq:polarWidths} in three-dimensional single-band tight-binding models satisfying conditions (i) and (ii) by integrating Eq.~\eqref{eq:ImPiExact} at $T=0$ over the full Brillouin zone for $\bm q=q\hat{\bm x}$ [Fig.~\ref{fig:crsb}(a), Appendix~\ref{app:lattice}].
We consider tetragonal planar $d$- and $g$-wave models and hexagonal planar $i$- and bulk $g$-wave models, each with a Fermi surface crossing the $k_z$ axis away from horizontal nodal planes.
At $q=10^{-7}$, the local exponents reach the predicted values $3/2$ (planar $g$), $4/3$ (planar $i$), and $5/3$ (bulk $g$) [Fig.~\ref{fig:crsb}(a)], and the ratio $\Gamma/\Gamma_{\mathrm{axis}}$ is within $1\%$ of unity in all three cases, confirming both the exponents and the prefactors of Eq.~\eqref{eq:widthL}.
For the planar $d$ wave, the logarithm enhances $\Gamma/q^2$ by a factor of $5.7$ from $q=0.1$ to $10^{-7}$, with $\Gamma/\Gamma_{\mathrm{axis}}\to1+O(1/\log q)$.

\textit{CrSb and materials outlook.}---CrSb is a NiAs-type antiferromagnetic metal with a N\'eel temperature $T_{\mathrm N}=733(4)$~K~\cite{SinghCrSb} and bulk $g$-wave splitting~\cite{Smejkal,Roig,Reimers}.
We computed the electronic structure of CrSb within density-functional theory without spin-orbit coupling using \texttt{Quantum ESPRESSO}~\cite{QE2009,QE2017,QE2020}, and constructed a $D_{6h}$-symmetrized Wannier model of Cr~$d$ and Sb~$p$ orbitals with \texttt{Wannier90}~\cite{Wannier90} [Appendix~\ref{app:crsb}].
A single orbital-singlet band crosses the Fermi level on the $\Gamma$--$A$ line at $k_z^*\simeq0.85\pi/c_{\mathrm{lat}}$, where $c_{\mathrm{lat}}$ is the $c$-axis lattice constant, so that conditions~(i) and (ii) hold.
This band has an axial Fermi velocity $|v_z|=4.66$~eV\,\AA\ in the Wannier model and forms a shallow $A$-point electron pocket of depth $0.22$~eV [Figs.~\ref{fig:crsb}(b) and \ref{fig:crsb}(e)].
At distance $\varrho$ from the axis crossing along the Fermi surface of the $A$-point pocket, the splitting follows $2d_{\mathrm{F}}\simeq(2A_3\varrho^3+b_5\varrho^5)\sin3\theta$ with $|A_3|=2.87$~eV\,\AA$^3$ and $b_5=-600$~eV\,\AA$^5$ [Fig.~\ref{fig:crsb}(c)].
The quintic term remains below $10\%$ of the cubic term up to $\Lambda\simeq0.031$~\AA$^{-1}$, where $2|A_3|\Lambda^3\simeq0.17$~meV.
Elsewhere in the Brillouin zone, additional Fermi sheets intersect the two horizontal and three vertical nodal planes along extensive nodal lines with $36$ off-axis saddle points [Fig.~\ref{fig:crsb}(e)].

We evaluate $E_{\mathrm{asym}}$ and $E_*$ of condition~(iii) from the Wannier electronic structure and the measured magnon speeds $c_\perp=0.408(9)$~eV\,\AA\ ($\bm q\perp\hat{\bm z}$) and $c_\parallel=0.386(2)$~eV\,\AA\ ($\bm q\parallel\hat{\bm z}$)~\cite{SinghCrSb}.
In the Wannier model, each band $n$ enters $\Delta^2\,\mathrm{Im}\,\Pi_{\phi\phi}^{xx}$ of Eq.~\eqref{eq:ImPiExact} with $d_n^2W_n$ in place of $\Delta^2\phi_{\bm k}^2$, where $2|d_n|$ is the spin splitting of band $n$ and $W_n$ is the squared orbital overlap between the opposite-spin states [Appendix~\ref{app:damping}].
For $\bm q\perp\hat{\bm z}$, the small $\tilde c_p=c_\perp\ll|v_z|$ suppresses $\Gamma_{\mathrm{axis}}$ relative to the multisheet background, which exceeds $\Gamma_{\mathrm{axis}}$ above $E_*\simeq6\times10^{-6}$~meV [Fig.~\ref{fig:crsb}(d)].
For $\bm q\parallel\hat{\bm z}$, the large $\tilde c_p=|v_z|\pm c_\parallel$ enhances $\Gamma_{\mathrm{axis}}$ so that the off-pocket background stays below $0.2\,\Gamma_{\mathrm{axis}}$ up to $\omega=0.38$~meV, whereas $E_{\mathrm{asym}}=(c_\parallel/\tilde c_p)\,2|A_3|\Lambda^3$ drops to $1.3\times10^{-2}$~meV [Fig.~\ref{fig:crsb}(d)].
Thus, in CrSb, the $q^{5/3}$ scaling appears at low energies, below $E_{\mathrm{asym}}$ for $\bm q\parallel\hat{\bm z}$ and below $E_*$ for $\bm q\perp\hat{\bm z}$, whereas at higher energies the damping could be governed by nodal lines and finite-splitting states.

The low-energy $q^{5/3}$ scaling identified in CrSb can be extended to higher energies by raising the upper bounds $E_{\mathrm{asym}}$ and $E_*$ of condition~(iii).
Because the size of the $A$-point pocket sets $E_{\mathrm{asym}}$ and the multisheet nodal background sets $E_*$, two materials-design guidelines follow for altermagnetic Fermi liquids.
First, a larger axis-crossing pocket increases $\Lambda$, which raises $E_{\mathrm{asym}}=(c/\tilde c_p)\,2|A_\ell|\Lambda^\ell$ as $\Lambda^\ell$ ($\Lambda^3$ for the bulk $g$ wave).
In CrSb itself, electron doping would shift the Fermi level upward along the orbital-singlet band [Fig.~\ref{fig:crsb}(b)], enlarging the $A$-point electron pocket and moving $k_z^*$ away from $A$, which increases $E_{\mathrm{asym}}$.
Second, fewer Fermi-surface nodal lines and off-axis saddle points reduce the off-axis contribution and raise $E_*$.

\textit{Summary and discussion.}---We have shown that the splitting density of states $\mathcal D(E)$ governs the linewidth of the Nambu--Goldstone magnon in an altermagnetic Fermi liquid, giving $\Gamma\sim q^2$ for nodal lines and the fractional power law $\Gamma\sim q^{1+2/\ell}$ for $\ell$-fold point nodes with $\ell>2$.
Observing the fractional power law requires an orbital-singlet Fermi pocket crossing the symmetry axis, together with magnon energies below the local-expansion scale $E_{\mathrm{asym}}$ and the off-axis crossover $E_*$.
The first-principles evaluation for CrSb demonstrates the low-energy $q^{5/3}$ scaling arising from an orbital-singlet $3$-fold point node on the $\Gamma$--$A$ line.
The analysis further establishes design principles for materials exhibiting the fractional power law at higher energies: larger axis-crossing pockets and fewer off-axis nodal-plane crossings, with electron doping offering a route in CrSb.
Since Eq.~\eqref{eq:GammaDOS} follows from the mean-field bands of Eq.~\eqref{eq:hmf} and the Nambu--Goldstone pole, the relation between $\Gamma$ and $\mathcal D(E)$ extends to other collinear metals with nodal even-parity spin splitting, such as the $\alpha$ phases of spin-channel Pomeranchuk instabilities~\cite{WuSpinPomeranchuk}.

Linewidths measured by inelastic neutron scattering probe the distribution of the spin splitting on the Fermi surface, because for fixed $\hat{\bm q}$ the contribution of patch $n$ to $\Gamma/q$ in Eq.~\eqref{eq:GammaDOS} is proportional to $E\mathcal D_n(E)$ at the resonant splitting $2E=(\tilde c_n/c)\omega$.
Because $\omega=cq$ vanishes at long wavelengths, the magnon damping probes small spin splittings near the Fermi-surface zeros.
Linewidth measurements thereby complement angle-resolved photoemission, which resolves spin splittings on a higher energy scale, as observed in CrSb~\cite{Reimers,DingCrSb}.
Moreover, $d_{\mathrm{F}}$ enters $\mathcal D(E)$ only through $|d_{\mathrm{F}}|$, so that the linewidth is the same in the two domains related by time reversal ($\Delta\to-\Delta$) and is unaffected by averaging over the domains observed in CrSb crystals~\cite{Biniskos,ZhangCrSb}.

Magnon damping near the Fermi-surface zeros closely parallels the nodal physics of unconventional superconductors.
The $q$ dependence of $\Gamma/q$ in Eq.~\eqref{eq:GammaDOS} is set by the product $E\mathcal D_n(E)$, which scales as $E$ for nodal lines and as $E^{2/\ell}$ for $\ell$-fold point nodes ($\ell>2$) [Eq.~\eqref{eq:polarDOSL}, Table~\ref{tab:classification}].
In nodal superconductors, the quasiparticle density of states $N(E)$ follows the same power counting, with $N(E)\sim E$ for line nodes and $E^{2/\ell}$ for linear ($\ell=1$) and quadratic ($\ell=2$) point nodes~\cite{SigristUeda,JoyntTaillefer,MatsudaReview}.
In the vortex state, the quasiparticle Doppler shift~\cite{Volovik1993} makes the contribution of each gap node to $N(E)$ depend on the magnetic-field direction~\cite{Vekhter,MatsudaReview,SakakibaraReview}.
For the magnon, the Doppler-shifted speed $\tilde c_n=|c-\bm v_n\cdot\hat{\bm q}|$ plays the corresponding role, so that rotating $\hat{\bm q}$ changes the contribution of each zero to $\Gamma$ according to the local Fermi velocity $\bm v_n$.
The dependence of the magnon linewidth on $q$ and $\hat{\bm q}$ can therefore be used to identify the order and Fermi velocity of each Fermi-surface zero of the spin splitting, in analogy with the determination of the gap structure of unconventional superconductors from low-temperature power laws and field-angle-resolved measurements~\cite{SigristUeda,YanaseReview,MatsudaReview,SakakibaraReview}.

\begin{acknowledgments}
\textit{Acknowledgments.}---The author is grateful to S.~Sumita and Y.~Yanase for fruitful discussions.
This work was supported by the UNIONTOOL Scholarship Foundation, the Uchida Energy Science Promotion Foundation, and MEXT Supporting Pioneering Research through AI for 1,000 Discovery challenges Program (SPReAD) Japan Grant Number JPMXP1726305043.
The author acknowledges the use of the AI-based tools GPT-6 (OpenAI), Claude Fable 5.2 and Opus 5.5 (Anthropic), and Gemini 4 (Google) for code generation, figure preparation, and language polishing.
All derivations, numerical results, and text were reviewed and verified by the author, who takes full responsibility for the content of the manuscript.
\end{acknowledgments}

\bibliography{refs}

\begin{thebibliography}{73}
\bibitem [{NoteStiffness()}]{NoteStiffness}%
  \BibitemOpen
  \bibinfo {note} {At $\bm q=\bm 0$, the spin-flip denominator
  $4\Delta^2\phi_{\bm k}^2-\omega^2$ combines with the vertices $\phi_{\bm
  k}^2=[(4\Delta^2\phi_{\bm k}^2-\omega^2)+\omega^2]/(4\Delta^2)$ to give
  $\mathrm{Re}\,\Pi_{\phi\phi}^{xx}(\bm 0,\omega)=\Pi_{\phi\phi}^{xx}(\bm
  0,0)+[\omega^2/(4\Delta^2)]\,\mathrm{Re}\,\Pi_{00}^{xx}(\bm 0,\omega)$, where
  $\Pi_{\phi\phi}^{xx}(\bm 0,0)=g(\bm 0)^{-1}$ from the self-consistency
  equation for $\Delta$. A sufficiently large $q^2$ coefficient of $g(\bm
  q)^{-1}$ ensures $\rho>0$ even when the electronic contribution to $\rho$
  from $-\Pi_{\phi\phi}^{xx}(\bm q,0)$ is nonpositive.}\BibitemShut {Stop}%
\bibitem [{NoteDoublet()}]{NoteDoublet}%
  \BibitemOpen
  \bibinfo {note} {The exponent of $E$ in Eq.~\eqref{eq:polarDOSL} is set by
  the radial power of $\varrho$ rather than by the angular harmonic. If the
  crossing band is orbitally degenerate on the axis, rotation-covariant orbital
  matrices can couple to lower powers of $\varrho$. For an orbital doublet in a
  hexagonal bulk $g$ wave, linear exchange and quadratic orbital terms combine
  into $d_{\mathrm{F}}\propto\varrho^2\sin(3\theta)$, which reduces the
  splitting density of states to the $\ell=2$ logarithmic form of
  Eq.~\eqref{eq:polarDOSD}.}\BibitemShut {Stop}%
\end{thebibliography}

\clearpage
\onecolumngrid
\begin{center}
 \textbf{\large End Matter}
\end{center}
\twocolumngrid
\appendix
\setcounter{secnumdepth}{1}

\section{Single-band lattice models}
\label{app:lattice}

For the four models of Fig.~\ref{fig:crsb}(a), we use the tetragonal and hexagonal dispersions
\begin{align}
 \xi_{\bm k}^{\mathrm{tet}}&=-2t(\cos k_x+\cos k_y)-4t'\cos k_x\cos k_y\nonumber\\
 &\quad-2t_z\cos k_z-\mu,
 \label{eq:xiTet}\\
 \xi_{\bm k}^{\mathrm{hex}}&=-2t\sum_{n=1}^{3}\cos(\bm k\cdot\bm a_n)-2t_z\cos k_z-\mu,
 \label{eq:xiHex}
\end{align}
with $\bm a_1=(1,0,0)$, $\bm a_2=(-1/2,\sqrt3/2,0)$, and $\bm a_3=-\bm a_1-\bm a_2$, where lengths are in units of the lattice constants and energies in units of $t$.
We take $t_z=0.8$ for both bands, with $t'=-0.3$ and $\mu=-2$ in Eq.~\eqref{eq:xiTet} and $\mu=-4.8$ in Eq.~\eqref{eq:xiHex}.
The planar $d$- and $g$-wave models use Eq.~\eqref{eq:xiTet} with magnon speed $c=3$, and the planar $i$- and bulk $g$-wave models use Eq.~\eqref{eq:xiHex} with $c=4$.
All models have the order-parameter amplitude $\Delta=0.4$ and the form factors
\begin{subequations}
 \label{eq:formFactors}
 \begin{align}
 \phi_{\bm k}^{d}&=N_\phi(\cos k_x-\cos k_y),\\
 \phi_{\bm k}^{g}&=N_\phi\sin k_x\sin k_y(\cos k_x-\cos k_y),\\
 \phi_{\bm k}^{i}&=N_\phi\prod_{n=1}^{3}\sin(\bm k\cdot\bm a_n)\sin(\bm k\cdot\bm b_n),\\
 \phi_{\bm k}^{\mathrm{bulk}\,g}&=N_\phi\sin k_z\sum_{n=1}^{3}\sin(\bm k\cdot\bm a_n),
 \end{align}
\end{subequations}
where $\bm b_1=\bm a_1-\bm a_2$, $\bm b_2=\bm a_2-\bm a_3$, $\bm b_3=\bm a_3-\bm a_1$, and $N_\phi$ normalizes the Fermi-surface maximum of $|\phi_{\bm k}|$ to unity.
Both Fermi surfaces cross the $k_z$ axis at $k_z=\pm2\pi/3$ for Eq.~\eqref{eq:xiTet} and $k_z=\pm\arccos(-3/4)\simeq\pm0.770\pi$ for Eq.~\eqref{eq:xiHex}, away from $k_z=0$ and $\pi$, giving two $\ell$-fold point nodes in each model.

\section{Electronic structure of \texorpdfstring{C\lowercase{r}S\lowercase{b}}{CrSb}}
\label{app:crsb}

CrSb has the NiAs-type structure with space group $P6_3/mmc$, in which Cr atoms with antiparallel moments occupy $(0,0,0)$ and $(0,0,1/2)$ and Sb atoms occupy the $2c$ positions.
We fixed the lattice constants at the experimental values $a_{\mathrm{lat}}=4.1243$~\AA\ and $c_{\mathrm{lat}}=5.4728$~\AA~\cite{DingCrSb}.
We performed collinear spin-polarized calculations without spin-orbit coupling using \texttt{Quantum ESPRESSO}~\cite{QE2009,QE2017,QE2020} with the Perdew--Burke--Ernzerhof functional~\cite{PBE}, GBRV ultrasoft pseudopotentials~\cite{GBRV} from the SSSP~1.3.0 library~\cite{SSSP}, wave-function and charge-density cutoffs of $55$ and $440$~Ry, a $12\times12\times10$ $\bm k$ mesh, and Marzari--Vanderbilt smearing~\cite{MV} of width $0.01$~Ry.
The self-consistent state has zero net magnetization and an absolute magnetization of $6.37\,\mu_{\mathrm B}$ per unit cell.

Along the $\Gamma$--$A$ line [Fig.~\ref{fig:crsb}(b)], a single band crosses the Fermi level $E_{\mathrm{F}}$ at $k_z^*=0.8486\,\pi/c_{\mathrm{lat}}$ with axial Fermi velocity $|v_z|=4.65$~eV\,\AA\ and lies $0.220$~eV below $E_{\mathrm{F}}$ at $A$.
The crossing band is an orbital singlet, with the nearest same-spin doublets at $0.59$~eV above and $1.83$~eV below $E_{\mathrm{F}}$.

\begin{figure}[tb]
 \centering
 \includegraphics[width=\columnwidth]{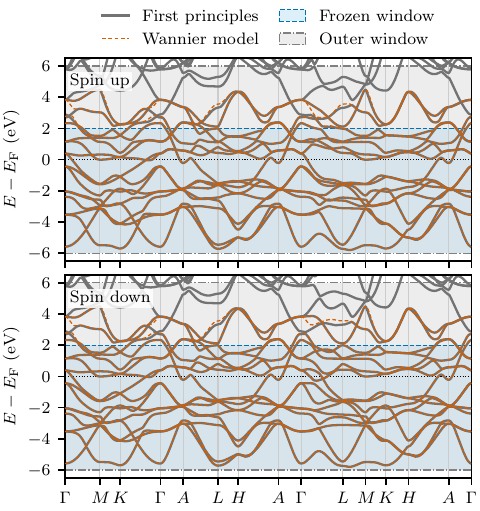}
 \caption{Bands of CrSb from the first-principles calculation (solid) and the Wannier model before symmetrization (dashed) for spin up (top) and spin down (bottom). The energy range covers all $16$ bands of the model, and the shaded regions and horizontal lines mark the frozen window from $-6$ to $2$~eV and the outer window from $-6$ to $6$~eV. The model departs from the first-principles bands only above the frozen window.}
 \label{fig:wannier}
\end{figure}

For the Wannier model, we constructed $16$ maximally localized Wannier functions per spin from Cr~$d$ and Sb~$p$ projections on a $12\times12\times10$ $\bm k$ mesh with \texttt{Wannier90}~\cite{Wannier90}, using a frozen window from $E_{\mathrm{F}}-6$~eV to $E_{\mathrm{F}}+2$~eV and an outer window of $E_{\mathrm{F}}\pm6$~eV.
Within the frozen window, the interpolated bands match the first-principles bands on the scale of Fig.~\ref{fig:wannier}.
Because the two spins are interpolated independently, we symmetrize the energy-ordered band energies $E_{sn}(\bm k)$ over the $24$ operations $g$ of $D_{6h}$ as
\begin{align}
 \xi_n(\bm k)&=\frac1{24}\sum_g\frac{E_{\uparrow n}(g\bm k)+E_{\downarrow n}(g\bm k)}{2}-E_{\mathrm{F}},\\
 d_n(\bm k)&=\frac1{24}\sum_g\chi_g\,\frac{E_{\downarrow n}(g\bm k)-E_{\uparrow n}(g\bm k)}{2},
\end{align}
where $\chi_g=-1$ for operations exchanging the two Cr sublattices and $\chi_g=1$ otherwise.
The symmetrized splitting $2|d_n(\bm k)|$ vanishes on the two horizontal nodal planes $k_z=0$ and $\pi/c_{\mathrm{lat}}$ and on the three vertical nodal planes containing the $\Gamma$--$A$ line and the $K$ points.

In the symmetrized model, the ninth and tenth bands cross $E_{\mathrm{F}}$.
The ninth band crosses the Fermi level on the $\Gamma$--$A$ line at $k_z^*=0.8485\,\pi/c_{\mathrm{lat}}$ with $|v_z|=4.66$~eV\,\AA\ and forms the $A$-point pocket, whose in-plane radius reaches $0.124$~\AA$^{-1}$ at $k_z=\pi/c_{\mathrm{lat}}$.
On the $A$-point pocket, we fit the third angular harmonic of $2d_{\mathrm{F}}$ to $2A_3\varrho^3+b_5\varrho^5$ over $0.003\le\varrho\le0.030$~\AA$^{-1}$, with $\varrho$ the distance along the Fermi surface from $k_z^*$, and obtain the values of $|A_3|$ and $b_5$ quoted in the main text [Fig.~\ref{fig:crsb}(c)].
The splitting $2|d_{\mathrm{F}}|$ reaches a maximum of $1.56$~meV at $\varrho\simeq0.10$~\AA$^{-1}$.
The Fermi surfaces of the two bands intersect the five nodal planes along the nodal lines of Fig.~\ref{fig:crsb}(e), on which $d_{\mathrm{F}}$ has $36$ saddle points, with $24$ on $k_z=0$ and $12$ on $k_z=\pi/c_{\mathrm{lat}}$.

\section{Magnon damping in the Wannier model of \texorpdfstring{C\lowercase{r}S\lowercase{b}}{CrSb}}
\label{app:damping}

\begin{table}[t]
 \caption{Coefficients of Eq.~\eqref{eq:Iasym} per unit cell in the Wannier model of CrSb for $\eta_{\mathrm{Cr}}=0.9$, with $c_\parallel=0.386$~eV\,\AA\ for $\bm q\parallel\hat{\bm z}$ and $c_\perp=0.408$~eV\,\AA\ for $\bm q\perp\hat{\bm z}$.}
 \label{tab:coeffs}
 \begin{ruledtabular}
  \begin{tabular}{lccc}
   & $a$ (eV\,\AA$^{8/3}$) & $b$ (eV\,\AA$^3$) & $d$ (eV\,\AA$^3$) \\
   \hline
   $\bm q\parallel\hat{\bm z}$ & $6.04\times10^{-2}$ & $-0.598$ & $1.14\times10^{-2}$ \\
   $\bm q\perp\hat{\bm z}$ & $1.10\times10^{-3}$ & $0.170$ & $1.58\times10^{-2}$ \\
  \end{tabular}
 \end{ruledtabular}
\end{table}

In the multiband model, Eq.~\eqref{eq:hmf} generalizes to $\frac12[H_\uparrow(\bm k)+H_\downarrow(\bm k)]\otimes\sigma_0-\frac12[H_\downarrow(\bm k)-H_\uparrow(\bm k)]\otimes\sigma_z$, where $\sigma_0$ and $\bm\sigma=(\sigma_x,\sigma_y,\sigma_z)$ are the $2\times2$ identity and Pauli matrices in spin space.
Here, $H_s(\bm k)$ acts on the orbital space and has eigenstates $\ket{\psi_{sn}^{\mathrm{orb}}(\bm k)}$ and eigenvalues $E_{sn}(\bm k)$ for $s\in\{\uparrow,\downarrow\}$.
Between the full Bloch states $\ket{\psi_{\uparrow n}^{\mathrm{orb}}(\bm k)}\otimes\ket{\uparrow}$ and $\ket{\psi_{\downarrow m}^{\mathrm{orb}}(\bm k)}\otimes\ket{\downarrow}$, the transverse exchange field $\frac12[H_\downarrow(\bm k)-H_\uparrow(\bm k)]\otimes\sigma_x$ has the matrix element $[(E_{\downarrow m}-E_{\uparrow n})/2]\,S_{mn}(\bm k)$ with the orbital-space inner product $S_{mn}(\bm k)=\braket{\psi_{\downarrow m}^{\mathrm{orb}}(\bm k)|\psi_{\uparrow n}^{\mathrm{orb}}(\bm k)}$.
Retaining only the intraband transitions $m=n$, which involve the small-splitting states near the nodal planes, we replace $\Delta^2\,\mathrm{Im}\,\Pi_{\phi\phi}^{xx}(\bm q,cq)$ of Eq.~\eqref{eq:ImPiExact} by
\begin{align}
 I(\bm q)={}&\pi V\sum_{n}\sum_{s=\pm1}\int\frac{d^3k}{(2\pi)^3}\,\bar d_n^{\,2}\,\bar W_n\,\delta(E_f-E_i-cq)\nonumber\\
 &\times\bigl[\theta(-E_i)-\theta(-E_f)\bigr],
 \label{eq:Icrsb}
\end{align}
where $E_i=\xi_n(\bm k)-sd_n(\bm k)$, $E_f=\xi_n(\bm k+\bm q)+sd_n(\bm k+\bm q)$, $\bar d_n=[d_n(\bm k)+d_n(\bm k+\bm q)]/2$, $\bar W_n=[W_n(\bm k)+W_n(\bm k+\bm q)]/2$, $W_n(\bm k)=|S_{nn}(\bm k)|^2$, and $V=80.62$~\AA$^3$.
Averaging $d_n$ and $W_n$ between $\bm k$ and $\bm k+\bm q$ differs from the midpoint evaluation at $\bm k+\bm q/2$ in Eq.~\eqref{eq:ImPiExact} only at $O(q^2)$ and leaves the asymptotic coefficients unchanged.
For a given magnon speed $c$, Eq.~\eqref{eq:Gamma} gives $\Gamma=I/(2\kappa\Delta^2cq)$, so that the ratio $\Gamma/\Gamma_{\mathrm{axis}}$ and the scales $E_{\mathrm{asym}}$ and $E_*$ are independent of $\kappa$.

We model the inner product between the opposite-spin spatial Wannier functions $\ket{w_{s\alpha\bm R}}$ of orbital $\alpha$ in unit cell $\bm R$ as $\braket{w_{\downarrow\alpha\bm R}|w_{\uparrow\beta\bm R'}}=\eta_\alpha\delta_{\alpha\beta}\delta_{\bm R\bm R'}$ with $\eta_\alpha=\eta_{\mathrm{Cr}}=0.9$ for Cr~$d$ orbitals and $\eta_\alpha=1$ for Sb~$p$ orbitals.
With the Wannier-basis eigenvectors $U_{s,\alpha n}(\bm k)$ of $H_s(\bm k)$, we obtain $S_{nn}(\bm k)=\sum_\alpha\eta_\alpha U_{\downarrow,\alpha n}^*(\bm k)U_{\uparrow,\alpha n}(\bm k)$, and we symmetrize $W_n(\bm k)$ under $D_{6h}$ in the same way as $\xi_n(\bm k)$.
On the Fermi surface, $W_n$ equals $0.072$ at the point nodes on the $\Gamma$--$A$ line and $0.14$ and $0.26$ at the leading saddle points.

At small $q$, we expand Eq.~\eqref{eq:Icrsb} as
\begin{equation}
 I(\bm q)\simeq aq^{8/3}+q^3\Bigl[b+d\log\frac{q_0}{q}\Bigr],
 \label{eq:Iasym}
\end{equation}
with $q_0=1$~\AA$^{-1}$, and evaluate $a$, $d$, and $b$ from the point nodes, saddle points, and nodal lines, respectively.
The axis term $aq^{8/3}=2\kappa\Delta^2cq\,\Gamma_{\mathrm{axis}}$ follows from Eq.~\eqref{eq:widthL} weighted by the overlap $W_p$ at each point node $p$,
\begin{equation}
 a=\sum_p\frac{2^{1/3}W_pVC_3\,c\,\tilde c_p^{5/3}}{96\pi^2|v_z|\,|A_3|^{2/3}},
 \label{eq:acoeff}
\end{equation}
where the sum runs over the two point nodes $p$ with $\tilde c_p=|v_z|\pm c_\parallel$ for $\bm q\parallel\hat{\bm z}$ and $\tilde c_p=c_\perp$ for $\bm q\perp\hat{\bm z}$.
The logarithmic coefficient $d$ is the sum of the contributions of the $36$ saddle points $j$,
\begin{equation}
 d=\sum_j d_j,\qquad
 d_j=\frac{W_jVc\,\tilde c_j^2}{16\pi^2v_{\mathrm{F},j}\sqrt{|h_{1,j}h_{2,j}|}},
 \label{eq:dcoeff}
\end{equation}
where $v_{\mathrm{F},j}$, $\tilde c_j=|c-\bm v_{\mathrm{F},j}\cdot\hat{\bm q}|$, and $W_j$ are evaluated at saddle point $j$, and $d_{\mathrm{F}}\simeq\frac12(h_{1,j}u_1^2+h_{2,j}u_2^2)$ with $h_{1,j}h_{2,j}<0$ in local orthonormal Fermi-surface coordinates $u_1$ and $u_2$.
The coefficient $b$ combines the nodal-line integral with the counterterms canceling the divergences at the point nodes and saddle points,
\begin{align}
 b={}&\lim_{\{R_p,E_{\mathrm{cut},j}\}\to0}\Biggl[\frac{Vc}{32\pi^2}\int_{L_{\mathrm{reg}}}\frac{W\tilde c^2\,d\ell}{|\bm v_{\mathrm{F}}\times\nabla d|}\nonumber\\
 &-\sum_p\frac{W_pVc\,\tilde c_p^2}{16\pi^2|v_z|\,|A_3|\,R_p}
 +\sum_j d_j\log\frac{2E_{\mathrm{cut},j}}{\tilde c_j q_0}\Biggr],
 \label{eq:bcoeff}
\end{align}
where $\tilde c=|c-\bm v_{\mathrm{F}}\cdot\hat{\bm q}|$ and $L_{\mathrm{reg}}$ denotes the Fermi-surface nodal lines of the two bands outside radius $R_p$ around each point node $p$ and outside the region $|\zeta_+|,|\zeta_-|<\sqrt{E_{\mathrm{cut},j}}$ around each saddle point $j$, with $\zeta_\pm=\sqrt{|h_{1,j}|/2}\,u_1\pm\sqrt{|h_{2,j}|/2}\,u_2$ (so that $|d_{\mathrm{F}}|\simeq|\zeta_+\zeta_-|$).

Table~\ref{tab:coeffs} lists $a$, $b$, and $d$ for CrSb, and the curves in Fig.~\ref{fig:crsb}(d) show $\Gamma/\Gamma_{\mathrm{axis}}=I/(aq^{8/3})$ from Eq.~\eqref{eq:Iasym}.
Six symmetry-related saddle points on $k_z=0$ with $v_{\mathrm{F}}=0.18$~eV\,\AA\ account for $87\%$ of $d$ for $\bm q\perp\hat{\bm z}$ and $92\%$ for $\bm q\parallel\hat{\bm z}$.
For $\bm q\parallel\hat{\bm z}$, the point-node counterterm in Eq.~\eqref{eq:bcoeff} makes $b<0$, keeping $\Gamma/\Gamma_{\mathrm{axis}}<1$.

The symbols in Fig.~\ref{fig:crsb}(d) show the hybrid response obtained by integrating Eq.~\eqref{eq:Icrsb} with an adaptive tetrahedron method inside boxes around the two point nodes and the $12$ saddle points with the largest $d_j$ and by adding the asymptotic contribution from outside the boxes.
For $\bm q\parallel\hat{\bm z}$, the hybrid response agrees with Eq.~\eqref{eq:Iasym} within $2.4\%$ up to $\omega=1.2\times10^{-2}$~meV, and the ratio $\Gamma/\Gamma_{\mathrm{axis}}$ decreases to $0.48$ at $\omega=0.17$~meV.

\end{document}